\documentclass[11pt]{article}

\usepackage[T2A,T1]{fontenc}
\usepackage[utf8]{inputenc}
\usepackage{lmodern}
\usepackage[russian,english]{babel}
\DeclareFontFamilySubstitution{T2A}{lmr}{cmr}
\usepackage[margin=1in]{geometry}
\usepackage{amsmath,amssymb,amsthm}
\usepackage{microtype}
\usepackage[hidelinks]{hyperref}

\allowdisplaybreaks
\providecommand{\tightlist}{\setlength{\itemsep}{0pt}\setlength{\parskip}{0pt}}

\numberwithin{equation}{section}

\theoremstyle{plain}
\newtheorem{theorem}{Theorem}[section]
\newtheorem{lemma}[theorem]{Lemma}
\newtheorem{proposition}[theorem]{Proposition}
\newtheorem{corollary}[theorem]{Corollary}
\theoremstyle{definition}
\newtheorem{definition}[theorem]{Definition}
\newtheorem*{problem}{Problem}
\theoremstyle{remark}
\newtheorem{remark}[theorem]{Remark}

\title{Optimal Information Rates for Polynomial Modular Secret Sharing}
\author{Uladzislau Matulis\\MSc in Physics and Mathematics\\
Institute of Mathematics of the National Academy of Sciences of Belarus\\\texttt{quarzzap@gmail.com}}
\date{}

\begin{document}
\maketitle

\begin{abstract}

Secret sharing supports collective control over sensitive information in applications such as distributed storage, threshold cryptography, and secure multiparty computation. A standard measure of its efficiency is the information rate, defined as the ratio of the secret size to the largest share size. We study the choice of participant moduli that maximizes the information rate of perfect polynomial modular secret sharing for a prescribed access structure. We represent the degrees of coalition least common multiples as linear functions of nonnegative weights indexed by subsets of participants. This representation applies to every family of participant moduli. After normalization, the maximum information rate is the optimal value of a linear program in these weights. A rational optimal solution yields moduli attaining this value over any prescribed finite field after a common scaling of degrees. Thus the optimal information rate depends only on the access structure. For multipartite access structures on \(n\) participants with \(k\) participant classes, symmetrization reduces the numbers of variables and constraints from \(O(2^n)\) to \(O(n^k)\) for fixed \(k\). To the best of our knowledge, this is the first algorithm that generates participant moduli with optimal information rate for arbitrary access structures.
\end{abstract}


\begin{otherlanguage}{russian}
\begin{center}
\textbf{Оптимальный информационный уровень полиномиальных модулярных схем разделения секрета}
\end{center}

\begin{abstract}
Разделение секрета обеспечивает коллективный контроль над конфиденциальной информацией в таких приложениях, как распределенное хранение данных, пороговая криптография и защищенные многосторонние вычисления. Стандартной мерой его эффективности служит информационный уровень, определяемый как отношение размера секрета к наибольшему размеру доли. Исследуется выбор модулей участников, максимизирующий информационный уровень совершенной полиномиальной модулярной схемы разделения секрета для заданной структуры доступа. Степени наименьших общих кратных модулей коалиций представляются линейными функциями неотрицательных весов, индексированных подмножествами участников. Это представление применимо к любому семейству модулей участников. После нормировки максимальный информационный уровень равен оптимальному значению задачи линейного программирования относительно этих весов. Рациональное оптимальное решение позволяет построить модули, достигающие этого значения над любым заданным конечным полем после общего масштабирования степеней. Таким образом, оптимальный информационный уровень зависит только от структуры доступа. Для многодольных структур доступа с \(n\) участниками и \(k\) классами участников симметризация сокращает число переменных и ограничений с \(O(2^n)\) до \(O(n^k)\) при фиксированном \(k\). Насколько нам известно, это первый алгоритм генерации модулей участников, обеспечивающий оптимальный информационный уровень для произвольных структур доступа.
\end{abstract}

\noindent\textbf{Ключевые слова:} разделение секрета; китайская теорема об остатках; модулярное разделение секрета; кольца полиномов; информационный уровень; линейное программирование.
\end{otherlanguage}

\section{Introduction}\label{sec:introduction}

Secret sharing distributes a secret among participants so that the coalitions
in a prescribed access structure can recover it. In a perfect scheme, all
other coalitions learn nothing about the secret. Keeping the shares small is
important in applications such as secure distributed storage and access
control {[}1{]}. The information rate is the ratio of the secret size to the
largest share size.

In polynomial modular secret sharing over \(F_q[x]\), the shares are residues
modulo participant polynomials, and reconstruction uses the Chinese remainder
theorem. Galibus and Matveev {[}2{]} gave an algorithm for generating moduli
that realize any access structure. This is known as the GM algorithm. Galibus,
Matveev, and Shenets {[}8{]} proved perfectness and ideality for polynomial
threshold schemes and characterized the access structures realizable with
pairwise coprime moduli. Criteria for perfectness and formulas for the
information rate were obtained by Shenets {[}3{]} and are presented in
{[}1{]}.

Both ideality and the realization of general access structures have since been studied by other research groups. Bozkurt, Kaya, and Selçuk {[}9{]} analyzed an integer adaptation of GM and
found that large moduli could make it impractical. Galibus and Matveev
{[}10{]} extended the algebraic construction to multivariate polynomial rings
using Gröbner bases.

The result on ideal polynomial threshold schemes established by Galibus, Matveev, and Shenets was later rediscovered by Ning et al., who subsequently acknowledged in a published correction {[}11{]} that the relevant results had already appeared in the literature. The GM construction was also rediscovered in the integer setting by Meng et al. {[}12{]}.

The GM algorithm settles the existence question, but choosing moduli with the
best possible information rate is a further problem. Its fixed pattern of
common factors can be inefficient even when the degrees are chosen optimally.
Shenets's 2024 survey {[}1, Theorem 3 and Corollary 4{]} gives an exact
formula for the largest information rate attainable within GM. For the
\((2,3)\)-threshold structure, this is \(1/2\), although pairwise coprime
moduli of equal degree give an ideal scheme with information rate \(1\)
{[}8{]}.

Matveev and Matulis \cite{matveev-matulis2020} analyzed the information rate of GM for threshold structures and introduced the method of partial unions for realizing general access structures. Our approach describes the same construction through pairwise coprime polynomial factors indexed by the subsets of participants that share them. This representation allows their degrees to be optimized by linear programming.

Optimization has been used in secret sharing to bound the information rate
through entropy inequalities {[}6{]} and to allocate component shares by
integer programming {[}7{]}. Jia et al. {[}13{]} use integer programming to
minimize the sum of the degrees of pairwise coprime polynomial moduli.
During the final preparation of this article, we became aware of a related
preprint {[}14{]}, which combines a similar common-factor decomposition
with an LP-based formulation to minimize the average share degree relative to the secret degree.

To maximize the information rate, we assign degree variables to common
factors indexed by nonempty subsets of the \(n\) participants. We prove that, for every family of participant moduli, all coalition least-common-multiple degrees admit a linear representation by nonnegative atom weights.
After normalization, the optimization is equivalent to a linear program.
We also prove that a rational optimal solution can always be converted into moduli
over any prescribed finite field, after a common scaling of degrees. The
algorithm therefore generates moduli with optimal information rate for every
access structure. The optimum is independent of the field and is always at
least the information rate obtained by GM. The direct LP has \(2^n+1\)
variables and \(O(2^n)\) constraints. For access structures invariant under
permutations within \(k\) participant classes, symmetrization reduces the
numbers of variables and constraints to \(O(n^k)\) for fixed \(k\).

\section{Preliminaries}\label{sec:preliminaries}

\subsection{Secret sharing}\label{sec:secret-sharing}

Let \(I = \{1,\dots,n\}\) be the set of participants. A subset
\(A \subseteq I\) is a \textbf{coalition}, and an \textbf{access
structure} on \(I\) is a family \(\Gamma \subseteq 2^{I}\) of coalitions
that is monotone:
\[A \in \Gamma, \ A \subseteq B \subseteq I \ \Longrightarrow\ B \in \Gamma .\]
We assume throughout that \(\varnothing\notin\Gamma\) and
\(I\in\Gamma\). The members of \(\Gamma\) are the \textbf{authorized}
coalitions, and the coalitions outside it, forming the family
\(\overline{\Gamma} = 2^{I} \setminus \Gamma\), are \textbf{forbidden}.

A \textbf{secret sharing scheme} realizing \(\Gamma\) distributes a
secret \(s\) among the participants, participant \(i\) receiving a share
\(s_i\), so that the shares of an authorized coalition determine \(s\)
while the shares of a forbidden one do not. The standard example is the
\textbf{\((t,n)\)-threshold} structure, in which \(A \in \Gamma\)
exactly when \(|A| \ge t\).

\subsection{Modular secret sharing}\label{sec:modular-protocol}

We use the polynomial modular construction described in {[}1{]}, with the notation of {[}4{]}.
Let \(F_q\) be the field with \(q\) elements. The dealer selects a nonconstant monic polynomial
\(m_0(x)\) and monic participant polynomials \(m_1(x),\dots,m_n(x)\in F_q[x]\).
Participant \(i\) owns the \textbf{modulus} \(m_i(x)\), and \(m_0(x)\) is the dealer's modulus.
The \textbf{secret} \(s(x)\) has degree less than \(\deg m_0\).
The dealer masks it using a random polynomial \(p(x)\), forming the \textbf{intermediary secret}
\[S(x) \;=\; m_0(x)\,p(x) + s(x) .\] Participant \(i\) receives the
\textbf{share} \[s_i(x) \;=\; S(x) \bmod m_i(x) .\] To recover the
secret, a coalition \(A \subseteq I\) combines its residues by the
Chinese remainder theorem, which determines \(S(x)\) modulo
\(\operatorname{lcm}(m_i : i \in A)\). The moduli and a public bound on the degree of \(S(x)\)
are chosen so that authorized coalitions recover \(S(x)\) uniquely.
They then obtain the secret as \(s(x)=S(x)\bmod m_0(x)\).

\subsection{Properties of a modular scheme}\label{sec:modular-properties}

A scheme is \textbf{perfect} if a forbidden coalition learns nothing at
all about the secret {[}1, Definition 1{]}.
Shenets's perfectness criterion {[}1, Theorem 2{]} (originally {[}3{]}) gives sufficient conditions for this construction: \(m_0\) is coprime to every \(m_i\) and \(\deg m_0\le M_2-M_1\), where
\[M_1 \;=\; \max_{B \in \overline{\Gamma}} \deg \operatorname{lcm}(m_i : i \in B) , \qquad M_2 \;=\; \min_{A \in \Gamma} \deg \operatorname{lcm}(m_i : i \in A) .\]
Following {[}1, Corollary 3{]}, we use these conditions with equality in the degree bound. Throughout the article, the dealer and participant moduli are chosen jointly so that
\[
\gcd(m_0,m_i)=1\quad(i\in I),\qquad \deg m_0=M_2-M_1.
\]
The dealer chooses \(p(x)\) uniformly and independently of the secret among the polynomials with \(\deg p<M_1\).
Then \(\deg S<M_2\), so every authorized coalition recovers \(S\), and the construction is perfect.

A scheme is \textbf{ideal} if it is perfect and no share is larger than
the secret. The \textbf{information rate}, defined as the ratio of the secret size to the largest share size, measures the efficiency of a perfect scheme in terms of share size. It equals one exactly when the scheme is ideal. In symbols,
\[\rho \;=\; \frac{\text{size of the secret}}{\max_{i \in I} \ \text{size of the share } s_i} ,\]
with sizes measured in bits {[}1, eq. (2){]}. For a perfect scheme,
\(0 < \rho \le 1\).

For this construction, the information rate is given by \cite[Corollary~3, eq.~(10)]{shenets2024}:
\[\rho \;=\; \frac{M_2 - M_1}{\max_{i \in I} \deg m_i} .\]

\section{Optimal moduli via linear programming}\label{sec:generating}

\subsection{Optimization problem and main result}\label{sec:optimization}

Using the information-rate formula of Section~\ref{sec:modular-properties}, we can state the optimization problem as follows.

\begin{problem}
Given an access structure \(\Gamma\) on \(I=\{1,\dots,n\}\) and a finite field \(F_q\), determine the maximum information rate among perfect polynomial modular schemes over \(F_q[x]\) realizing \(\Gamma\), and construct participant moduli attaining it.
\end{problem}

For a family of participant moduli and a coalition \(K\subseteq I\), write
\[
D(K)=\deg\operatorname{lcm}(m_i:i\in K),\qquad D(\varnothing)=0.
\]
For a single participant, write \(D(i)=D(\{i\})=\deg m_i\). Then \(M_1=\max_{B\in\overline\Gamma}D(B)\) and \(M_2=\min_{A\in\Gamma}D(A)\), so the objective is
\begin{equation}\label{eq:rate-objective}
\rho=\frac{M_2-M_1}{\max_{i\in I}D(i)}
=\frac{\displaystyle\min_{A\in\Gamma}D(A)-\max_{B\in\overline\Gamma}D(B)}{\displaystyle\max_{i\in I}D(i)},
\end{equation}
with \(M_1<M_2\) as required by the perfectness criterion. Write \(\Gamma_{\min}\) for the minimal authorized coalitions and \(\overline\Gamma_{\max}\) for the maximal forbidden ones. Since \(D\) is monotone under inclusion, the minimum and maximum in \eqref{eq:rate-objective} can be taken over these boundary families.

Introduce nonnegative real variables \(x=(x_S)_{\varnothing\ne S\subseteq I}\) and define
\[
D_x(K)=\sum_{S:S\cap K\ne\varnothing}x_S,\qquad D_x(i)=D_x(\{i\}).
\]
The variable \(x_S\) represents the degree assigned to a factor shared by precisely the participants in \(S\). Section~\ref{sec:atoms} establishes the relation between these atom weights and coalition lcm degrees. We measure the weights relative to the largest participant degree, leading to the bounds \(D_x(i)\le1\); Section~\ref{sec:normalization} justifies this normalization. We can now define the normalized program; its variables \(y_1,y_2\) represent bounds on forbidden and authorized coalition degrees, respectively.

\begin{definition}[normalized linear program]\label{def:normalized-lp}
For an access structure \(\Gamma\), let \(\mathrm{LP}(\Gamma)\) be the linear program
\begin{equation}\label{eq:normalized-lp}
\begin{aligned}
\text{maximize}\quad & y_2-y_1 \\
\text{subject to}\quad
&D_x(A)\ge y_2 &&(A\in\Gamma_{\min}),\\
&D_x(B)\le y_1 &&(B\in\overline\Gamma_{\max}),\\
&D_x(i)\le1 &&(i\in I),\\
&x_S\ge0 &&(\varnothing\ne S\subseteq I),\\
&y_1,y_2\ge0.
\end{aligned}
\end{equation}
\end{definition}

The main theorem identifies the optimum in Definition~\ref{def:normalized-lp} with the maximum information rate.

\begin{theorem}\label{thm:optimal-moduli}
For every finite field \(F_q\), the optimal value of \(\mathrm{LP}(\Gamma)\) equals the largest information rate of a perfect polynomial modular scheme over \(F_q[x]\) realizing \(\Gamma\). The program has a rational optimal solution, and such a solution yields participant moduli attaining this rate.
\end{theorem}

The proof has two main ingredients. First, coalition lcm degrees admit a linear representation by nonnegative atom weights. Second, scale invariance allows rational weights to be realized over any prescribed finite field without changing the information rate. Sections~\ref{sec:atoms} and~\ref{sec:normalization} establish these facts and prove Theorem~\ref{thm:optimal-moduli}; Section~\ref{sec:construction} gives the construction of optimal moduli. Section~\ref{sec:symmetrization} uses symmetries of the access structure to reduce the numbers of variables and constraints.

\subsection{Atomic representation and realization}\label{sec:atoms}

The moduli may share irreducible factors with different multiplicities. The following representation accounts for these overlaps using one nonnegative weight for each nonempty subset of participants.

\begin{lemma}[atomic representation]\label{lem:atomic-representation} Let \(m_1,\dots,m_n\in F_q[x]\) be nonzero monic polynomials, and \(I=\{1,\dots,n\}\). Then there exist \(2^n - 1\) nonnegative integers \(x_S\), indexed by the nonempty subsets \(S\subseteq I\), such that
\begin{equation}\label{eq:atomic-representation}
D(K)=\deg\operatorname{lcm}(m_i:i\in K)=\sum_{S:S\cap K\ne\varnothing}x_S=D_x(K)
\qquad(K\subseteq I).
\end{equation}
\end{lemma}

\begin{proof}
We use induction on \(N=\sum_{i\in I}\deg m_i\).

If \(N=0\), then every \(m_i=1\). Taking \(x_S=0\) for every nonempty \(S\subseteq I\) gives the required formula.

Suppose that \(N>0\). Choose a monic irreducible polynomial \(\pi\) that divides at least one modulus, and let
\[
S=\{i\in I:\pi\mid m_i\}.
\]
Remove one copy of \(\pi\) from every modulus that contains it:
\[
m_i'=
\begin{cases}
m_i/\pi, & i\in S,\\
m_i, & i\notin S.
\end{cases}
\]
Let
\[
D'(K)=\deg\operatorname{lcm}(m_i':i\in K).
\]
Then for every coalition \(K\),
\[
D(K)=D'(K)+
\begin{cases}
\deg\pi, & S\cap K\ne\varnothing,\\
0, & S\cap K=\varnothing.
\end{cases}
\]
Indeed, if \(K\) meets \(S\), dividing all moduli in \(K\) that contain \(\pi\) by \(\pi\) decreases the largest multiplicity of \(\pi\) among those moduli by exactly one. The multiplicities of all other irreducible factors are unchanged. If \(K\) does not meet \(S\), none of its moduli changes.

The sum of the degrees of the \(m_i'\) is smaller than \(N\). By the induction hypothesis, there are nonnegative integers \(x_T'\) such that
\[
D'(K)=D_{x'}(K)=\sum_{T:T\cap K\ne\varnothing}x_T'.
\]
Define
\[
x_T=
\begin{cases}
x_S'+\deg\pi, & T=S,\\
x_T', & T\ne S.
\end{cases}
\]
By the preceding recurrence and the definition of \(x_T\),
\[
D(K)=\sum_{T:T\cap K\ne\varnothing}x_T=D_x(K)
\]
for every \(K\subseteq I\). This completes the induction. \end{proof}

\textbf{Moduli from coprime atoms.} The converse construction uses pairwise coprime monic polynomials \(g_S\), with \(g_S=1\) for zero weights. Set
\[
m_i=\prod_{S\ni i}g_S\qquad(i\in I).
\]
Pairwise coprimality gives
\[
\operatorname{lcm}(m_i:i\in K)=\prod_{S:S\cap K\ne\varnothing}g_S.
\]
Thus, if \(\deg g_S=x_S\), then \(D(K)=D_x(K)\) for every coalition \(K\). We call \(g_S\) the \textbf{atom with support \(S\)} and \(x_S\) its \textbf{degree}. There are \(2^n-1\) atom types.

Over a prescribed finite field, the required pairwise coprime polynomials can always be obtained after a common scaling of rational weights. The next lemma includes the dealer modulus in this construction.

\begin{lemma}[realization over a fixed field]\label{lem:fixed-field}
Let \((x_S)\) be nonnegative rational weights indexed by the nonempty subsets of \(I\), and let \(h>0\) be rational. For every finite field \(F_q\), there are an integer \(\lambda>0\) and pairwise coprime monic polynomials \(g_S,m_0\in F_q[x]\) such that
\[
\deg g_S=\lambda x_S,\qquad \deg m_0=\lambda h,
\]
where \(g_S=1\) if \(x_S=0\). The participant moduli \(m_i=\prod_{S\ni i}g_S\) then satisfy \(D(K)=\lambda D_x(K)\) for every coalition \(K\).
\end{lemma}

\begin{proof} Let \(L\) be a common denominator of the \(x_S\) and \(h\), and let \(\delta\) be the smallest positive number among the integers \(Lx_S\) and \(Lh\). The number of monic irreducible polynomials of degree \(d\) over \(F_q\) tends to infinity with \(d\) \cite[p.~46, eq.~(2)]{galibus-matveev2007}. Hence there is an integer \(N\) such that at least \(2^n\) such polynomials exist in every degree \(d\ge N\). Choose an integer \(k>0\) with \(k\delta\ge N\) and put \(\lambda=kL\). Every required positive degree is then at least \(N\). There are at most \(2^n-1\) nonzero atoms and one dealer modulus, so we can choose distinct monic irreducible polynomials of the required degrees. They are pairwise coprime. Set \(g_S=1\) for zero weights. The preceding lcm identity gives \(D(K)=\lambda D_x(K)\). \end{proof}

\begin{remark}\label{rem:replacement}
The atomic representation \eqref{eq:atomic-representation} does \emph{not} say that every family of moduli literally factors as \(m_i = \prod_{S \ni i} g_S\) with pairwise coprime \(g_S\). That is false in general: for \(m_1 = \pi^2\) and \(m_2 = \pi\) such a factorization is impossible. In this example, \(x_{\{1\}} = x_{\{1,2\}} = \deg \pi\) and \(x_{\{2\}} = 0\). When available over the chosen field, take coprime monic polynomials \(g_{\{1\}}\) and \(g_{\{1,2\}}\), both of degree \(\deg \pi\), and put \(g_{\{2\}} = 1\). The replacement family is

\[m_1' = g_{\{1\}}g_{\{1,2\}}, \qquad m_2' = g_{\{1,2\}}.\]

Writing \(D'\) for the replacement family, the values agree:

\[
\begin{aligned}
D(\varnothing) &= D'(\varnothing) = 0, & D(\{1\}) &= D'(\{1\}) = 2\deg\pi, \\
D(\{2\}) &= D'(\{2\}) = \deg\pi, & D(\{1,2\}) &= D'(\{1,2\}) = 2\deg\pi.
\end{aligned}
\]

Since the optimization in \eqref{eq:rate-objective} depends only on the values \(D(K)\), we may replace \(m_i\) by \(m_i'\).
\end{remark}

\subsection{Normalization and optimality}\label{sec:normalization}

For nonnegative weights, \(D_{\lambda x}(K)=\lambda D_x(K)\) whenever \(\lambda>0\). Hence common scaling preserves the information rate given by \eqref{eq:rate-objective}. The constraints \(D_x(i)\le1\) in \eqref{eq:normalized-lp} normalize the largest participant degree; rational weights can subsequently be realized by Lemma~\ref{lem:fixed-field}.

The following lemma records the properties of optimal solutions needed to construct participant moduli from the normalized program.

\begin{lemma}[optimal solutions of the normalized program]\label{lem:optimal-solutions}
The program \(\mathrm{LP}(\Gamma)\) has a positive optimal value attained at a rational feasible point. Moreover, every optimal solution \((x,y_1,y_2)\) satisfies
\begin{equation}\label{eq:optimal-tightness}
\begin{gathered}
y_2=\min_{A\in\Gamma_{\min}}D_x(A),\qquad
y_1=\max_{B\in\overline\Gamma_{\max}}D_x(B),\\
\max_{i\in I}D_x(i)=1.
\end{gathered}
\end{equation}
\end{lemma}

\begin{proof}
The GM algorithm [2, Theorem 2.2] gives moduli realizing \(\Gamma\). By Lemma~\ref{lem:atomic-representation}, their coalition degrees have an atomic representation. Dividing its weights by the largest modulus degree \(d>0\) and setting \(y_1=M_1/d\), \(y_2=M_2/d\) gives a rational feasible point of \eqref{eq:normalized-lp} with positive objective. On the other hand, every feasible point satisfies, for any \(A\in\Gamma_{\min}\),
\[
y_2-y_1\le y_2\le D_x(A)\le\sum_{i\in A}D_x(i)\le n.
\]
The feasible region is nonempty and the objective is bounded above, so the maximum is attained \cite[Section~7.4, p.~92]{schrijver1986}. Since all coefficients and right-hand sides in the linear program are rational, an optimal solution can be chosen rational \cite[Corollary~10.2a(i), pp.~122--123]{schrijver1986}.

If either of the first two equalities in \eqref{eq:optimal-tightness} failed at an optimal solution, \(y_2\) could be increased or \(y_1\) decreased while preserving feasibility and improving the objective. For the last equality, put \(d=\max_iD_x(i)\). Positivity of the optimal value implies \(d>0\). If \(d<1\), dividing all variables by \(d\) preserves feasibility and increases the positive objective, a contradiction.
\end{proof}

We can now prove Theorem~\ref{thm:optimal-moduli}.

\begin{proof}[Proof of Theorem~\ref{thm:optimal-moduli}] Let participant moduli realizing \(\Gamma\) over \(F_q[x]\) be given, with the dealer modulus chosen as in Section~\ref{sec:modular-properties}. By Lemma~\ref{lem:atomic-representation}, they admit integer atom weights \(x\) with \(D_x(K)=D(K)\) for all \(K\). Put \(d=\max_iD_x(i)>0\). Then
\[
\left(\frac{x}{d},\frac{M_1}{d},\frac{M_2}{d}\right)
\]
is feasible for \eqref{eq:normalized-lp}, with objective value \((M_2-M_1)/d=\rho\). Thus the LP optimum is at least every attainable information rate.

Conversely, Lemma~\ref{lem:optimal-solutions} provides a rational optimal solution \((x,y_1,y_2)\) with \(h=y_2-y_1>0\). Apply Lemma~\ref{lem:fixed-field} to obtain participant moduli and a dealer modulus over \(F_q[x]\). By \eqref{eq:optimal-tightness}, their coalition degrees satisfy
\[
M_1=\lambda y_1,\qquad M_2=\lambda y_2,\qquad
\max_i\deg m_i=\lambda.
\]
The dealer modulus is coprime to all participant moduli and has degree \(\lambda h=M_2-M_1\). Applying the construction of Section~\ref{sec:modular-properties} to these moduli gives a perfect polynomial modular scheme with information rate
\[
\rho=\frac{\lambda(y_2-y_1)}{\lambda}=y_2-y_1.
\]
This attains the LP optimum over the prescribed field and proves the theorem. \end{proof}

\subsection{Constructing optimal moduli}\label{sec:construction}

The proof gives the following procedure for obtaining moduli from a rational optimal solution \((x^{*},y_1^{*},y_2^{*})\) of \(\mathrm{LP}(\Gamma)\).

\begin{enumerate}
\tightlist
\item \textbf{Choose the scale.} Put \(h=y_2^{*}-y_1^{*}\). Choose \(\lambda>0\) as in Lemma~\ref{lem:fixed-field}, so that the required degrees are integers and enough pairwise coprime polynomials exist over \(F_q[x]\).
\item \textbf{Choose pairwise coprime polynomials.} Choose monic atom polynomials \(g_S\) and a dealer modulus \(m_0\) jointly so that they are pairwise coprime, with \(\deg g_S=\lambda x_S^{*}\) and \(\deg m_0=\lambda h\), as ensured by Lemma~\ref{lem:fixed-field}. Set \(g_S=1\) for zero weights.
\item \textbf{Form the participant moduli.} Put \(m_i=\prod_{S\ni i}g_S\).
\end{enumerate}

By \eqref{eq:optimal-tightness} and Section~\ref{sec:modular-properties}, these moduli define a perfect polynomial modular scheme with information rate equal to the LP optimum. The common scaling does not change the rate.

\textbf{Size of the program.} There are \(2^n-1\) atom variables and two scalars \(y_1,y_2\), hence \(2^n+1\) variables in total. Apart from nonnegativity, the program has \(|\Gamma_{\min}|+|\overline\Gamma_{\max}|+n\) constraints. Thus both counts are \(O(2^n)\).

\subsection{Example: the \texorpdfstring{$(2,3)$}{(2,3)}-threshold structure}\label{sec:threshold-example}

Let \(I=\{1,2,3\}\) and
\[
\Gamma_{\min}=\big\{\{1,2\},\{1,3\},\{2,3\}\big\},
\qquad
\overline{\Gamma}_{\max}=\big\{\{1\},\{2\},\{3\}\big\}.
\]
There are seven atom variables, abbreviated as \(x_1,x_2,x_3,x_{12},x_{13},x_{23},x_{123}\). In this notation, \(\mathrm{LP}(\Gamma)\) is
\[
\begin{aligned}
\text{maximize}\quad & y_2 - y_1 \\
\text{subject to}\quad
& D_x(\{1,2\})=x_1+x_2+x_{12}+x_{13}+x_{23}+x_{123}\ge y_2, \\
& D_x(\{1,3\})=x_1+x_3+x_{12}+x_{13}+x_{23}+x_{123}\ge y_2, \\
& D_x(\{2,3\})=x_2+x_3+x_{12}+x_{13}+x_{23}+x_{123}\ge y_2, \\
& D_x(1)=x_1+x_{12}+x_{13}+x_{123}\le y_1, \\
& D_x(2)=x_2+x_{12}+x_{23}+x_{123}\le y_1, \\
& D_x(3)=x_3+x_{13}+x_{23}+x_{123}\le y_1, \\
& D_x(1)=x_1+x_{12}+x_{13}+x_{123}\le1, \\
& D_x(2)=x_2+x_{12}+x_{23}+x_{123}\le1, \\
& D_x(3)=x_3+x_{13}+x_{23}+x_{123}\le1, \\
& x_S\ge0\quad(\varnothing\ne S\subseteq I),\qquad y_1,y_2\ge0.
\end{aligned}
\]

The solutions in this paper were found using SciPy's \texttt{linprog} interface to HiGHS. Their optimality is verified analytically below and in Appendix~\ref{app:two-thirds}.

An optimal solution is
\[x_1 = x_2 = x_3 = 1, \qquad x_{12} = x_{13} = x_{23} = x_{123} = 0 .\]
Here \(y_1=1\), \(y_2=2\), and
\[\rho = \frac{y_2 - y_1}{\max_i D_x(i)} = \frac{2-1}{1} = 1 .\]
Since every perfect scheme has information rate at most \(1\) (Section~\ref{sec:modular-properties}), this solution is optimal. The displayed weights are normalized; multiplying all degrees by any positive integer \(k\) gives
\[
x_1=x_2=x_3=k,\qquad x_{12}=x_{13}=x_{23}=x_{123}=0,
\]
with \(y_1=k\), \(y_2=2k\), and the same rate \(\rho=1\).

For a realization over a prescribed field, choose \(k\) large enough that the atom polynomials and dealer modulus of the required degrees can be chosen pairwise coprime, as in Lemma~\ref{lem:fixed-field}. Choose pairwise coprime monic polynomials \(g_1,g_2,g_3\) of degree \(k\), and set every shared atom \(g_{12},g_{13},g_{23},g_{123}\) equal to \(1\). Then
\[
\begin{aligned}
m_1&=\prod_{S\ni1}g_S=g_1g_{12}g_{13}g_{123}=g_1, \\
m_2&=\prod_{S\ni2}g_S=g_2g_{12}g_{23}g_{123}=g_2, \\
m_3&=\prod_{S\ni3}g_S=g_3g_{13}g_{23}g_{123}=g_3.
\end{aligned}
\]
Finally, choose \(m_0\) of degree \(k\) coprime to \(g_1,g_2,g_3\). For example, over \(F_5\) with \(k=1\), one may take
\[
g_1=x,\qquad g_2=x+1,\qquad g_3=x+2,\qquad m_0=x+3.
\]
Thus the linear program recovers a pairwise-coprime polynomial threshold construction.

\section{Symmetrization for multipartite access structures}\label{sec:symmetrization}

The direct program \eqref{eq:normalized-lp} has \(2^n-1\) atom variables. When the access
structure is invariant under permutations within participant classes,
the optimum can be attained with atom weights invariant under the same
permutations. The atom weights can then be grouped by the numbers of
participants from each class in their supports, reducing the program without
changing the optimal information rate.

Following the standard terminology, \(\Gamma\) is
\emph{\(k\)-partite}, or multipartite, with respect to a partition
\(I=I_1\sqcup\cdots\sqcup I_k\) into nonempty classes if every
permutation within each class preserves \(\Gamma\) {[}15{]}.
Equivalently, membership of a
coalition \(K\) in \(\Gamma\) depends only on its profile
\(\Phi(K)=(|K\cap I_1|,\ldots,|K\cap I_k|)\). The case \(k=2\) is
called bipartite.

For multipartite structures, we symmetrize the atom-degree LP by
averaging over automorphisms
\cite[Section~3]{farras-metcalf-burton-padro-vazquez2012} (see also {[}17, Section 3{]}). Write
\(S_{I_j}\) for the permutation group of \(I_j\), and
put \(G=S_{I_1}\times\cdots\times S_{I_k}\). The group \(G\) acts on
atom-weight vectors on the right by \((x\cdot g)_S=x_{gS}\). The
\emph{\(G\)-symmetrization} of \(x\) is
\[
\bar x_S=\frac{1}{|G|}\sum_{g\in G}x_{gS}.
\]

We can now record the corresponding symmetrization statement for \eqref{eq:normalized-lp}.

\begin{proposition}[symmetrization of the atom-degree LP]\label{prop:symmetrization}
Suppose that \(\Gamma\) is
multipartite with respect to \(I_1,\ldots,I_k\). Then
\(\mathrm{LP}(\Gamma)\) has a rational optimal solution for which
\(x_S=x_T\) whenever \(\Phi(S)=\Phi(T)\).
\end{proposition}

\begin{proof} Take a rational optimal solution \((x,y_1,y_2)\), whose existence follows from
Theorem~\ref{thm:optimal-moduli}. The definition of \(D_x\) gives
\(D_{x\cdot g}(K)=D_x(gK)\). Since \(g\) preserves
\(\Gamma\), it permutes both the minimal authorized and maximal forbidden
coalitions. It also permutes the singleton constraints \(D_x(i)\le1\).
Thus \((x\cdot g,y_1,y_2)\) is feasible with the same objective value for
every \(g\in G\). Averaging these points over \(G\) gives the rational
optimal point \((\bar x,y_1,y_2)\). If \(T=hS\)
for some \(h\in G\), then
\(\bar x_T=|G|^{-1}\sum_{g\in G}x_{ghS}=\bar x_S\), because \(gh\)
ranges over \(G\) as \(g\) does. Thus the atom weights are constant on
the \(G\)-orbits of nonempty subsets. Two subsets lie in the same orbit
exactly when they have the same profile, since \(G\) contains all
permutations within each class.
\end{proof}

We next write the reduced program explicitly. Put \(n_j=|I_j|\) and
\(P=\prod_{j=1}^k\{0,\ldots,n_j\}\). For each
\(r\in P\setminus\{0\}\), let \(z_r\) be the weight of
\emph{each} atom whose support has profile \(r\). Thus \(x_S=z_{\Phi(S)}\) for every nonempty \(S\subseteq I\).
To compute the degree for a
coalition of profile \(p\), count the atoms of each profile that meet
it. There are \(\prod_j\binom{n_j}{r_j}\) supports of profile \(r\),
and \(\prod_j\binom{n_j-p_j}{r_j}\) of them are disjoint from the
coalition. For \(p\in P\), this gives the degree function on profiles:
\begin{equation}\label{eq:profile-degree}
\widehat D_z(p)=\sum_{r\in P\setminus\{0\}}
\left(\prod_{j=1}^{k}\binom{n_j}{r_j}
      -\prod_{j=1}^{k}\binom{n_j-p_j}{r_j}\right)z_r,
\qquad \binom{u}{v}=0\quad(v>u).
\end{equation}
The two degree functions satisfy \(D_x(K)=\widehat D_z(\Phi(K))\) for every
coalition \(K\).

For a family \(C\) of coalitions, write
\(\Phi(C)=\{\Phi(K):K\in C\}\), and let \(e_j\) be the profile of one
participant in class \(I_j\). By
Proposition~\ref{prop:symmetrization}, we may restrict \eqref{eq:normalized-lp} to atom weights that are constant
on profiles. Coalitions with the same profile then give identical
constraints, so the reduced program is
\begin{equation}\label{eq:profile-lp}
\begin{aligned}
\text{maximize}\quad & y_2-y_1\\
\text{subject to}\quad
&\widehat D_z(p)\ge y_2 &&(p\in \Phi(\Gamma_{\min})),\\
&\widehat D_z(p)\le y_1 &&(p\in \Phi(\overline\Gamma_{\max})),\\
&\widehat D_z(e_j)\le1 &&(1\le j\le k),\\
&z_r\ge0 &&(r\in P\setminus\{0\}),\\
&y_1,y_2\ge0.
\end{aligned}
\end{equation}
The reduced program has the same optimum and gives the following computational consequence.

\begin{corollary}\label{cor:reduced-lp}
For a multipartite access structure, \eqref{eq:profile-lp} has the same optimal value as \eqref{eq:normalized-lp}. A rational optimal solution yields optimal participant moduli over any prescribed finite field after a common scaling of degrees. For fixed \(k\), the optimal information rate can be computed in time polynomial in \(n\), given the partition and the boundary profile sets \(\Phi(\Gamma_{\min})\) and \(\Phi(\overline\Gamma_{\max})\).
\end{corollary}

\begin{proof} Every feasible point of \eqref{eq:profile-lp} expands to a feasible point of \eqref{eq:normalized-lp} by setting \(x_S=z_{\Phi(S)}\). Proposition~\ref{prop:symmetrization} gives an optimal point of \eqref{eq:normalized-lp} of this form, so the two programs have the same optimum. Theorem~\ref{thm:optimal-moduli} and Lemma~\ref{lem:fixed-field} give the claimed realization over any prescribed finite field. The program \eqref{eq:profile-lp} has \(\prod_j(n_j+1)-1\) atom variables and at most \(2\prod_j(n_j+1)+k\) access and normalization constraints, apart from nonnegativity. These counts are \(O(n^k)\) for fixed \(k\), and the integer coefficients in \eqref{eq:profile-degree} have \(O(n)\) bits. Rational linear programming therefore computes the optimum in polynomial time \cite[Theorem~13.4, p.~170]{schrijver1986}. \end{proof}

Taking \(k=1\) in Corollary~\ref{cor:reduced-lp} gives \(n\) atom variables for a threshold structure; for a bipartite structure, the count is \((n_1+1)(n_2+1)-1\).

The following threshold example illustrates the reduction. A non-threshold example is treated in Appendix~\ref{app:two-thirds}.

\noindent\textbf{Threshold example.} For the \((2,3)\)-threshold structure
of Section~\ref{sec:threshold-example}, take the single class \(I_1=I\). The direct LP has seven
atom variables and nine degree constraints, while the nonzero support
profiles \(1,2,3\) give three variables \(z_1,z_2,z_3\) in \eqref{eq:profile-lp}.
The boundary profile sets are \(\Phi(\Gamma_{\min})=\{2\}\) and
\(\Phi(\overline\Gamma_{\max})=\{1\}\). Substitution into
\eqref{eq:profile-degree} gives the complete reduced LP:
\[
\begin{aligned}
\text{maximize}\quad & y_2-y_1\\
\text{subject to}\quad
&2z_1+3z_2+z_3\ge y_2,\\
&z_1+2z_2+z_3\le y_1,\\
&z_1+2z_2+z_3\le1,\\
&z_1,z_2,z_3,y_1,y_2\ge0.
\end{aligned}
\]
An optimal point is \(z_1=1\), \(z_2=z_3=0\), \(y_1=1\), and
\(y_2=2\), giving the same rate \(1\) as in Section~\ref{sec:threshold-example}.

\section*{Conclusion}

We have reduced the maximization of the information rate in polynomial modular secret sharing to an exact linear program. The atomic representation covers arbitrary families of participant moduli, and rational optimal solutions yield moduli attaining the optimum over any prescribed finite field after a common scaling of degrees. For multipartite access structures, symmetrization reduces the program to variables and constraints indexed by profiles. Access policies that treat participants as interchangeable within roles or groups have precisely this symmetry. For a fixed number of such classes, the reduced program has polynomial size, making the method applicable beyond the small instances accessible to the direct exponential formulation.

Further research may clarify how the optimal information rate depends analytically on the access structure. Another direction is to develop algorithms for generating participant moduli without solving a linear program. In particular, it would be useful to obtain faster constructions with a guaranteed additive error of at most \(\varepsilon\) in the information rate relative to the optimum.

\section*{Acknowledgements}

The author thanks Gennadii Matveev for suggesting this problem in 2018 and,
together with Anna Osinovskaya, for listening to and commenting on the
developing solution and draft.

\noindent\textbf{Funding.} This work was supported by the Institute of Mathematics of the National Academy of Sciences of Belarus as part of the ``Convergence--2030'' National Research Program, Research Project 1.02.1.

\appendix
\section{A non-threshold example with \texorpdfstring{$\rho=2/3$}{rho = 2/3}}\label{app:two-thirds}

We first solve the direct atom-degree program and construct optimal moduli. We then apply class symmetry to obtain a smaller program with the same optimum.

Let \(I=\{1,2,3,4\}\) and \[
\Gamma_{\min}=\big\{\{1,2,3\},\{1,2,4\},\{1,3,4\}\big\},
\qquad
\overline{\Gamma}_{\max}=\big\{\{1,2\},\{1,3\},\{1,4\},\{2,3,4\}\big\}.
\] Thus an authorized coalition must contain participant \(1\) and at
least two of the other three participants. This is not a threshold
structure: \(\{1,2,3\}\) is authorized whereas \(\{2,3,4\}\) is
forbidden, although both coalitions have size \(3\).

\subsection{The direct atom-degree program}\label{app:two-thirds-direct}

\textbf{The linear program.} There are \(15\) atom variables and \(11\) degree constraints: three authorized, four forbidden, and four normalization constraints. We
abbreviate \(x_{\{1,2\}}\) as \(x_{12}\), and similarly for the other
nonempty subsets of \(I\). To write the program compactly, put \[
T=\sum_{\varnothing\ne S\subseteq I}x_S.
\] Since \(D_x(K)\) sums the weights of atoms whose supports meet \(K\), it equals \(T\) minus the sum of the weights of atoms whose supports are contained in \(I\setminus K\). Thus
\(\mathrm{LP}(\Gamma)\) is
\begin{align*}
\mathrm{maximize}\quad & y_2-y_1 \\
\mathrm{subject\ to}\quad
&D_x(\{1,2,3\})=T-x_4\ge y_2, \\
&D_x(\{1,2,4\})=T-x_3\ge y_2, \\
&D_x(\{1,3,4\})=T-x_2\ge y_2, \\
&D_x(\{1,2\})=T-x_3-x_4-x_{34}\le y_1, \\
&D_x(\{1,3\})=T-x_2-x_4-x_{24}\le y_1, \\
&D_x(\{1,4\})=T-x_2-x_3-x_{23}\le y_1, \\
&D_x(\{2,3,4\})=T-x_1\le y_1, \\
&D_x(1)=x_1+x_{12}+x_{13}+x_{14}+x_{123}+x_{124}+x_{134}+x_{1234}\le1, \\
&D_x(2)=x_2+x_{12}+x_{23}+x_{24}+x_{123}+x_{124}+x_{234}+x_{1234}\le1, \\
&D_x(3)=x_3+x_{13}+x_{23}+x_{34}+x_{123}+x_{134}+x_{234}+x_{1234}\le1, \\
&D_x(4)=x_4+x_{14}+x_{24}+x_{34}+x_{124}+x_{134}+x_{234}+x_{1234}\le1, \\
&x_S\ge0\quad(\varnothing\ne S\subseteq I),\qquad y_1,y_2\ge0.
\end{align*}

\textbf{A feasible solution.} The following rational feasible solution attains
information rate \(2/3\): \[
x_1=1,
\qquad
x_2=x_3=x_4=x_{23}=x_{24}=x_{34}=\frac13,
\] with all other atom degrees equal to \(0\), together with \(y_1=2\)
and \(y_2=8/3\). This is the normalized solution: \(D_x(i)=1\) for all
four participants.

\begin{proof}[Proof of optimality]
For any feasible solution, the LP constraints
and the definition of \(D_x\) give
\[
\begin{aligned}
3y_2
&\le D_x(\{1,2,3\})+D_x(\{1,2,4\})+D_x(\{1,3,4\})\\
&\le D_x(\{1,3\})+D_x(\{1,4\})+D_x(\{2,3,4\})+D_x(1)+D_x(2)\\
&\le 3y_1+2.
\end{aligned}
\]
The middle inequality holds because its right-hand side minus its
left-hand side is
\[
2x_{12}+x_{13}+x_{14}+2x_{123}+2x_{124}+x_{134}+x_{234}+2x_{1234}\ge0.
\]
Thus \(y_2-y_1\le2/3\). The displayed feasible solution attains this
bound, proving optimality.
\end{proof}

\textbf{Constructing the moduli.} Choose a positive integer \(k\) as in Section~\ref{sec:construction} and multiply all degrees by \(3k\). This clears denominators and
gives \[
x_1=3k,
\qquad
x_2=x_3=x_4=x_{23}=x_{24}=x_{34}=k,
\] with \(y_1=6k\), \(y_2=8k\), and the same rate \(2/3\). Choose
pairwise coprime monic polynomials
\(g_1,g_2,g_3,g_4,g_{23},g_{24},g_{34}\) such that \(\deg g_1=3k\) and
every other polynomial has degree \(k\). Set \(g_S=1\) for the eight
atom types with \(x_S=0\). The corresponding moduli are \[
\begin{aligned}
m_1&=\prod_{S\ni1}g_S
=g_1g_{12}g_{13}g_{14}g_{123}g_{124}g_{134}g_{1234}=g_1, \\
m_2&=\prod_{S\ni2}g_S
=g_2g_{12}g_{23}g_{24}g_{123}g_{124}g_{234}g_{1234}=g_2g_{23}g_{24}, \\
m_3&=\prod_{S\ni3}g_S
=g_3g_{13}g_{23}g_{34}g_{123}g_{134}g_{234}g_{1234}=g_3g_{23}g_{34}, \\
m_4&=\prod_{S\ni4}g_S
=g_4g_{14}g_{24}g_{34}g_{124}g_{134}g_{234}g_{1234}=g_4g_{24}g_{34}.
\end{aligned}
\]

\textbf{Checking the boundary coalitions.} Every modulus has degree
\(3k\). The least-common-multiple degrees of the minimal authorized
coalitions are \[
\begin{aligned}
D(\{1,2,3\})&=\deg\operatorname{lcm}(m_1,m_2,m_3)
=\deg(g_1g_2g_3g_{23}g_{24}g_{34})=8k, \\
D(\{1,2,4\})&=\deg\operatorname{lcm}(m_1,m_2,m_4)
=\deg(g_1g_2g_4g_{23}g_{24}g_{34})=8k, \\
D(\{1,3,4\})&=\deg\operatorname{lcm}(m_1,m_3,m_4)
=\deg(g_1g_3g_4g_{23}g_{24}g_{34})=8k.
\end{aligned}
\] For the maximal forbidden coalitions, \[
\begin{aligned}
D(\{1,2\})&=\deg\operatorname{lcm}(m_1,m_2)
=\deg(g_1g_2g_{23}g_{24})=6k, \\
D(\{1,3\})&=\deg\operatorname{lcm}(m_1,m_3)
=\deg(g_1g_3g_{23}g_{34})=6k, \\
D(\{1,4\})&=\deg\operatorname{lcm}(m_1,m_4)
=\deg(g_1g_4g_{24}g_{34})=6k, \\
D(\{2,3,4\})&=\deg\operatorname{lcm}(m_2,m_3,m_4)
=\deg(g_2g_3g_4g_{23}g_{24}g_{34})=6k.
\end{aligned}
\] Therefore \[
M_2=8k,\qquad M_1=6k,\qquad
\rho=\frac{8k-6k}{3k}=\frac23.
\] To complete the construction, choose \(m_0\) of degree \(M_2-M_1=2k\)
coprime to all four moduli.

\textbf{A concrete realization over \(F_2\).} Take \(k=4\) and \[
\begin{aligned}
g_1&=(x^3+x+1)^4, &
g_2&=x^4, &
g_3&=(x+1)^4, &
g_4&=(x^2+x+1)^2, \\
g_{23}&=x^4+x+1, &
g_{24}&=x^4+x^3+1, &
g_{34}&=x^4+x^3+x^2+x+1.
\end{aligned}
\] These atom polynomials are pairwise coprime and have the required
degrees. They give \[
\begin{aligned}
m_1&=g_1=(x^3+x+1)^4, \\
m_2&=g_2g_{23}g_{24}=x^4(x^4+x+1)(x^4+x^3+1), \\
m_3&=g_3g_{23}g_{34}=(x+1)^4(x^4+x+1)(x^4+x^3+x^2+x+1), \\
m_4&=g_4g_{24}g_{34}=(x^2+x+1)^2(x^4+x^3+1)(x^4+x^3+x^2+x+1).
\end{aligned}
\] One may take \[
m_0=x^8+x^4+x^3+x+1.
\] This polynomial is irreducible over \(F_2\), hence coprime to all
four participant moduli, and has the required degree \(2k=8\). By
Section~\ref{sec:modular-properties}, these moduli give a perfect modular realization of
\(\Gamma\) with information rate \(2/3\).

\subsection{Reduction by class symmetry}\label{app:two-thirds-symmetry}

We now apply the symmetrization of Section~\ref{sec:symmetrization}. The access structure is bipartite with classes \(I_1=\{1\}\) and \(I_2=\{2,3,4\}\).
There are seven nonzero support profiles.
The authorized boundary profile set is \(\Phi(\Gamma_{\min})=\{(1,2)\}\),
and the forbidden one is
\(\Phi(\overline\Gamma_{\max})=\{(1,1),(0,3)\}\).
Thus \eqref{eq:profile-lp} has seven atom variables and five degree constraints, compared with fifteen and eleven in Section~\ref{app:two-thirds-direct}:
\(\widehat D_z(1,2)\ge y_2\);
\(\widehat D_z(1,1)\le y_1\) and \(\widehat D_z(0,3)\le y_1\); and
\(\widehat D_z(1,0)\le1\) and \(\widehat D_z(0,1)\le1\).
The optimal solution from Section~\ref{app:two-thirds-direct} is represented by
\(z_{(1,0)}=1\), \(z_{(0,1)}=z_{(0,2)}=1/3\), and all other \(z_r=0\).
It gives \(\widehat D_z(1,2)=8/3\),
\(\widehat D_z(1,1)=\widehat D_z(0,3)=2\), and
\(\widehat D_z(1,0)=\widehat D_z(0,1)=1\), so the reduced LP has the
same optimal rate \(2/3\).


\begin{thebibliography}{18}
\small

\bibitem{shenets2024} N. N. Shenets. On modular (CRT-based) secret sharing. \emph{Journal of
Computer Virology and Hacking Techniques}, 20(4):765--782, 2024.
doi:\href{https://doi.org/10.1007/s11416-024-00530-4}{\nolinkurl{10.1007/s11416-024-00530-4}}.

\bibitem{galibus-matveev2007} T. Galibus, G. Matveev. Generalized Mignotte's sequences over polynomial
rings. \emph{Electronic Notes in Theoretical Computer Science}, 186:43--48,
2007. doi:\href{https://doi.org/10.1016/j.entcs.2006.12.044}{\nolinkurl{10.1016/j.entcs.2006.12.044}}.

\bibitem{shenets2010} N. N. Shenets. On the information rate of modular secret sharing schemes.
\emph{Doklady of the National Academy of Sciences of Belarus}, 54(6):9--12, 2010.
(In Russian.)

\bibitem{matveev-matulis2018} G. V. Matveev, V. V. Matulis. Perfect verification of modular scheme.
\emph{Journal of the Belarusian State University. Mathematics and
Informatics}, 2018(2):4--9. (In Russian.)
\url{https://www.mathnet.ru/eng/bgumi1}.

\bibitem{schrijver1986} A. Schrijver. \emph{Theory of Linear and Integer Programming}. Chichester: Wiley, 1986. 471~p. ISBN: 0-471-90854-1.

\bibitem{padro-vazquez-yang2013} C. Padró, L. Vázquez, A. Yang. Finding lower bounds on the complexity of
secret sharing schemes by linear programming. \emph{Discrete Applied
Mathematics}, 161(7--8):1072--1084, 2013. doi:\href{https://doi.org/10.1016/j.dam.2012.10.020}{\nolinkurl{10.1016/j.dam.2012.10.020}}.

\bibitem{iwamoto-yamamoto-ogawa2007} M. Iwamoto, H. Yamamoto, H. Ogawa. Optimal multiple assignments based on
integer programming in secret sharing schemes with general access structures.
\emph{IEICE Transactions on Fundamentals of Electronics, Communications and
Computer Sciences}, E90-A(1):101--112, 2007. doi:\href{https://doi.org/10.1093/ietfec/e90-a.1.101}{\nolinkurl{10.1093/ietfec/e90-a.1.101}}.

\bibitem{galibus-matveev-shenets2008} T. Galibus, G. Matveev, N. Shenets. Some structural and security properties of
the modular secret sharing. In \emph{10th International Symposium on Symbolic
and Numeric Algorithms for Scientific Computing (SYNASC 2008)}, pages
197--200. IEEE, 2008. doi:\href{https://doi.org/10.1109/SYNASC.2008.14}{\nolinkurl{10.1109/SYNASC.2008.14}}.

\bibitem{bozkurt-kaya-selcuk2010} \.{I}. N. Bozkurt, K. Kaya, A. A. Selçuk. Secret sharing for general access
structures. In \emph{Information Security and Cryptology}, Ankara, Turkey, May 2010.
\url{https://www.cs.bilkent.edu.tr/~selcuk/publications/AB_ISC10.pdf}.

\bibitem{galibus-matveev2012} T. Galibus, G. Matveev. Finite fields, Gröbner bases and modular secret
sharing. \emph{Journal of Discrete Mathematical Sciences and Cryptography},
15(6):339--348, 2012. doi:\href{https://doi.org/10.1080/09720529.2012.10698386}{\nolinkurl{10.1080/09720529.2012.10698386}}.

\bibitem{ning-et-al2021} Y. Ning, F. Miao, W. Huang, K. Meng, Y. Xiong, X. Wang. Correction to:
Constructing ideal secret sharing schemes based on Chinese remainder theorem.
In \emph{Advances in Cryptology---ASIACRYPT 2018}, Lecture Notes in Computer
Science 11274, page C1. Springer, 2021. doi:\href{https://doi.org/10.1007/978-3-030-03332-3_20}{\nolinkurl{10.1007/978-3-030-03332-3_20}}.

\bibitem{meng-et-al2018} K. Meng, F. Miao, Y. Yu, C. Lu. A universal secret sharing scheme with general
access structure based on CRT. In \emph{2018 17th IEEE International
Conference on Trust, Security and Privacy in Computing and Communications /
12th IEEE International Conference on Big Data Science and Engineering
(TrustCom/BigDataSE)}, pages 142--148. IEEE, 2018.
doi:\href{https://doi.org/10.1109/TrustCom/BigDataSE.2018.00031}{\nolinkurl{10.1109/TrustCom/BigDataSE.2018.00031}}.

\bibitem{jia-et-al2022} X. Jia, Y. Guo, X. Luo, D. Wang, C. Zhang. A perfect secret sharing scheme for
general access structures. \emph{Information Sciences}, 595:54--69, 2022.
doi:\href{https://doi.org/10.1016/j.ins.2022.02.016}{\nolinkurl{10.1016/j.ins.2022.02.016}}.

\bibitem{jia-yu-ouyang2026} X. Jia, T. Yu, S. Ouyang, H. Zhou. Constructing perfect secret sharing
schemes under general access structures based on the Generalized Chinese
Remainder Theorem. SSRN preprint, 2026. doi:\href{https://doi.org/10.2139/ssrn.6849411}{\nolinkurl{10.2139/ssrn.6849411}}.

\bibitem{farras-marti-farre-padro2012} O. Farr\`as, J. Mart\'{\i}-Farr\'{e}, C. Padr\'{o}.
Ideal multipartite secret sharing schemes. \emph{Journal of Cryptology},
25(3):434--463, 2012. doi:\href{https://doi.org/10.1007/s00145-011-9101-6}{\nolinkurl{10.1007/s00145-011-9101-6}}.

\bibitem{farras-metcalf-burton-padro-vazquez2012} O. Farr\`as,
J. R. Metcalf-Burton, C. Padr\'{o}, L. V\'{a}zquez. On the optimization
of bipartite secret sharing schemes. \emph{Designs, Codes and
Cryptography}, 63(2):255--271, 2012.
doi:\href{https://doi.org/10.1007/s10623-011-9552-7}{\nolinkurl{10.1007/s10623-011-9552-7}}.

\bibitem{csirmaz-matus-padro2024} L. Csirmaz, F. Mat\'{u}\v{s}, C. Padr\'{o}.
Bipartite secret sharing and staircases. \emph{Discrete Mathematics},
347(5):113909, 2024. doi:\href{https://doi.org/10.1016/j.disc.2024.113909}{\nolinkurl{10.1016/j.disc.2024.113909}}.

\bibitem{matveev-matulis2020} G. V. Matveev, V. V. Matulis. Non-threshold modular secret sharing. In \emph{Theoretical and Applied Cryptography: Proceedings of the International Scientific Conference, Minsk, October 20--21, 2020}, edited by Yu. S. Kharin et al., pages 43--47. Belarusian State University, Minsk, 2020. (In Russian.) ISBN: 978-985-566-924-2.
\url{https://elib.bsu.by/handle/123456789/269362}.

\end{thebibliography}
\end{document}